%% file: main.tex
\documentclass[twocolumn]{article}
\usepackage{parskip}
\usepackage{amssymb}
\usepackage{amsmath}
\usepackage{fullpage}
\usepackage{authblk}
\usepackage{blindtext}
\usepackage{siunitx}
\usepackage{float}
\usepackage{caption}
\usepackage[superscript,nomove]{cite}
\usepackage{hyperref}
\usepackage[normalem]{ulem}
\usepackage{graphicx}
\usepackage{cancel}
\usepackage{pifont}
\usepackage{diagbox}
\usepackage[percent]{overpic}
\usepackage{tikz}
\usetikzlibrary{arrows.meta,positioning,calc,fit}
\usetikzlibrary{shapes.geometric}
\usepackage{widetext}
\usepackage{lipsum}
\usepackage{booktabs}
\usepackage{tabularx}
\usepackage{subcaption}
\usepackage{caption}
\usepackage{subcaption}
\usepackage{cuted}
\usepackage{orcidlink}
\usepackage{stfloats}
\makeatletter \renewcommand{\@citess}[1]{\textsuperscript{[#1]}} \makeatother

\title{Statistical prediction of vacancy thermodynamics and stress coupling in chalcogen-alloyed TMDs}
\author[1, 2]{\small Jacob Jeffries \orcidlink{0000-0002-8852-6765} \thanks{jwjeffr@g.clemson.edu}}
\author[2]{Austin Ellis \orcidlink{0009-0007-1031-132X}}
\author[2]{Samantha Ellis \orcidlink{0009-0007-8760-2627}}
\author[1, 3]{Enrique Martinez \orcidlink{0000-0002-2690-2622}}
\author[2]{Eva Zarkadoula \orcidlink{0000-0002-6886-9664} \thanks{zarkadoulae@ornl.gov}}
\affil[1]{Department of Materials Science and Engineering, Clemson University, Clemson, SC 29634, USA}
\affil[2]{Center for Nanophase Materials Sciences, Oak Ridge National Laboratory, Oak Ridge, TN 37831, USA}
\affil[3]{School of Automotive and Mechanical Engineering, Clemson University, Clemson, SC 29634, USA}
\date{\small \today}

\renewenvironment{abstract}
 {\quotation\small\noindent\rule{\linewidth}{.5pt}\par\smallskip
  {\centering\bfseries\abstractname\par}\medskip}
 {\par\noindent\rule{\linewidth}{.5pt}\endquotation}

\begin{document}

\twocolumn[
  \begin{@twocolumnfalse}
  \maketitle
    \begin{abstract}
        The prediction and characterization of vacancy properties in complex, two-dimensional solid solutions is of particular interest for understanding functionalization and synthesis of transition metal dichalcogenides (TMDs). In this work, we combine statistical models for point defect thermodynamics and a tensor cluster expansion technique to predict thermodynamic vacancy formation energies and areas in $H$-$M(\text{S},\text{Se},\text{Te})_2$ monolayers as a function of chalcogen composition with \textit{ab-initio} accuracy, where $M$ is a transition metal $\text{W}$, $\text{Mo}$, and $\text{Ta}$. We find that, in contrast to the $\text{W}$- and $\text{Mo}$-based monolayers, the vacancy formation area in $H$-$\text{Ta}(\text{S},\text{Se},\text{Te})_2$ strongly depends on the composition in the chalcogen layers, consistent with the electronic structure of the vacancies in the homogeneous TMDs. Our findings show possible implications for applications of novel TMD alloys for catalysis and strain-induced functionalization.
    \end{abstract}
  \vspace{0.5cm}
  \end{@twocolumnfalse}
]

\begin{figure*}[!b]
\footnotesize
\noindent
\rule{\linewidth}{.5pt}
Notice: This manuscript has been coauthored by UT-Battelle, LLC, under contract DE-AC05-00OR22725 with the US Department of Energy (DOE). The US government retains and the publisher, by accepting the article for publication, acknowledges that the US government retains a nonexclusive, paid-up, irrevocable, worldwide license to publish or reproduce the published form of this manuscript, or allow others to do so, for US government purposes. DOE will provide public access to these results of federally sponsored research in accordance with the DOE Public Access Plan (\url{https://www.energy.gov/doe-public-access-plan}).
\end{figure*}

\input{sections/introduction}
\input{sections/theory-and-methods}
\input{sections/results}
\input{sections/discussion}
\input{sections/limitations}
\input{sections/conclusions}
\input{sections/data_availability}
\input{sections/acknowledgements}
\input{sections/disclaimer}

\bibliography{bibfile.bib}

\end{document}

%% file: sections/introduction.tex
\section{Introduction}

Although their concentrations are often small, point defects strongly influence diffusion, phase stability, mechanical response, carrier transport, optical recombination, and chemical reactivity. Vacancies, for example, provide the exchange mechanism required for substitutional diffusion, while defect-induced electronic states can trap or donate charge carriers and alter the Fermi level. In concentrated alloys, these effects become particularly complex because chemically distinct atoms create a distribution of local environments. Consequently, a point defect in a multicomponent solid is not characterized by a single formation energy or migration barrier, but by an ensemble of defect configurations whose properties depend on the surrounding chemical arrangement \cite{freysoldt2014first, belak2015effect, linton2025mechanistic}.

Transition-metal dichalcogenides (TMDs), with the general formula $MX_2$, where $M$ is a transition metal, typically Mo or W, and $X$ is $\text{S}$, $\text{Se}$, or $\text{Te}$, are especially sensitive to point defects. Their atomically thin structure, weak van der Waals interlayer bonding, and composition-dependent electronic structure have motivated extensive interest in electronics, optoelectronics, valley physics, catalysis, and flexible devices. In particular, monolayer TMDs can exhibit direct band gaps and strong light–matter interactions, while their properties can be tuned through the choice of metal, chalcogen, thickness, strain, and composition \cite{mak2010atomically, wang2012electronics, chhowalla2013chemistry, manzeli20172d, susarla2017quaternary, mahjouri2016tailoring}. The same structural features that make TMDs technologically attractive also amplify the influence of point defects: a large fraction of the atoms lie at or near a surface, and the pristine basal plane is nominally free of dangling bonds. Removing a chalcogen therefore creates under-coordinated metal atoms and a chemically and electronically distinct local environment.

Point defects are not introduced only intentionally. They also arise naturally during the synthesis and processing of TMDs. Chemical vapor deposition (CVD) and related deposition-based approaches are intrinsically nonequilibrium processes in which the local metal-to-chalcogen chemical potential, precursor flux, substrate interaction, and growth kinetics determine the populations of vacancies and antisites. Direct STEM studies of CVD-grown $\text{Mo}\text{S}_2$ have observed monosulfur and disulfur vacancies, metal–sulfur vacancy complexes, antisites, and adatoms \cite{zhou2013intrinsic}. Chalcogen alloying introduces an additional source of chemical complexity because the identity and availability of the chalcogen species can vary across the growing layer. Irradiation provides another important pathway for defect formation, as energetic atoms can displace chalcogen atoms from TMD lattices and produce local environments that evolve with continued exposure, as observed during the selenization of $\text{WS}_2$ by pulsed laser deposition (PLD) \cite{lin2020low} and in simulations of damage accumulation in polycrystalline $\text{MoS}_2$ \cite{moore2026irradiation}. Understanding how the energetics and chemical environments govern vacancy formation is, therefore, necessary both for interpreting measurements and for controlling defect populations during synthesis and processing.

The characterization of point defects in concentrated alloys presents a related but distinct challenge. In a conventional compound, a vacancy formation energy is often reported for a small number of symmetry-equivalent sites. In a concentrated alloy, however, chemically inequivalent local environments break this degeneracy. Two vacancies of the same nominal type can have substantially different formation energies because their neighboring atoms differ in identity and arrangement. The resulting defect population is governed by a competition between the configurational entropy of the alloy and the local energetic preferences of the defect.

Statistical-mechanical approaches have been developed to describe vacancy concentrations in multicomponent solids while accounting for chemical order and local-environment fluctuations. In our recent work we introduced a Langmuir-like framework in which each lattice site is treated as a set of competing occupancy states, allowing vacancy concentrations and effective formation quantities to be computed in arbitrarily complex concentrated solid solutions \cite{jeffries2025prediction}. This framework was subsequently extended to describe self-interstitial configurations and composition-dependent defect thermodynamics in concentrated Fe-Cr and Cu-Ni alloys \cite{jeffries2026general}. These studies emphasize that ensemble averages and distributions of local defect properties are more physically meaningful than a single formation energy obtained from one representative configuration, and form a framework in which these distributions are mappable to an interpretable thermodynamic observable.

The corresponding literature for concentrated TMD alloys remains limited, primarily considering alloys on the transition-metal sublattice. For example, Li et al. showed that isoelectronic substitution of tungsten into the metal layer of $\text{Mo}\text{Se}_2$ significantly reduced $\text{Se}$ vacancy concentration \cite{li2017suppression}, while Huang et al. demonstrated that defect deep levels can be effectively suppressed in the $\text{Mo}_{1-x}\text{W}_x\text{S}_2$ system at low $\text{W}$ concentrations. More directly related to this study, Gao et al. examined point defects in the metal-sublattice alloy ($\text{W}\text{Mo}\text{Nb}\text{Ta}\text{V}\text{S}_2$) using density functional theory (DFT) calculations \cite{gao2025point}. They found that sulfur vacancies and sulfur-on-metal antisites are among the most favorable point defects and that the distribution of defect formation energies broadens as the number of metallic components increases. This broadening reflects the increasingly diverse local chemical environments surrounding each defect. These results establish the importance of local chemistry in concentrated TMDs, motivating the investigation of the complementary problem of point defects in alloys where the chemical disorder resides on the chalcogen sublattice. Furthermore, given the high computational cost of these DFT calculations, a broader search within chemical space remains largely intractable, especially as the number of chemical species increases.

In this work, we capture this configurational complexity by employing a tensor cluster expansion (TCE) \cite{jeffries2026generalized} model, learning local vacancy formation energies directly from a generalized broken-bond model in the $H$-$M(\text{S}_{1-x-y}\text{Se}_x\text{Te}_y)_2$ monolayer system, where the $H$ phase denotes trigonal prismatic coordination of the metal atoms. Using this approach, we quantify the thermodynamic stability of chalcogen vacancies and its sensitivity to mechanical loading. We find that alloying the chalcogen layer strongly influences the stress dependence of vacancy formation, despite having little effect on the formation energies themselves.

This approach enables us to not only move beyond a small set of ordered supercells, but also to efficiently characterize vacancy properties across the chemically diverse configuration space. By combining a concentrated chalcogen alloy with an ensemble-based configurational model, this work provides a framework for understanding how local chemical disorder controls point-defect energetics in compositionally complex two-dimensional materials.

%% file: sections/theory-and-methods.tex
\section{Theory}

In this work, we model vacancies as distinct microstates within a constrained anisotropic ensemble in which the in-plane lattice parameters can fluctuate, while the out-of-plane lattice parameter stays fixed. In this ensemble, the probability of a microstate $\mu$ is proportional to the Boltzmann factor:

\begin{equation}
    p_\mu \propto \exp\left(-\frac{E_\mu - \tau A_\mu - \sum_\alpha \mu_\alpha N_{\alpha,\mu}}{k_BT}\right)
\end{equation}

where $E_\mu$, $A_\mu$, and $N_{\alpha,\mu}$ are respectively the energy, area, and number of $\alpha$ atoms in microstate $\mu$, $k_B$ is the Boltzmann constant, $T$ is temperature, $\tau$ is the in-plane stress, and $\mu_\alpha$ is the chemical potential of atom type $\alpha$. Then, the area $A_\mu$ is $\left \| \mathbf{a}_\mu\times\mathbf{b}_\mu\right\|$, where $\mathbf{a}_\mu$ and $\mathbf{b}_\mu$ are the relaxed in-plane lattice parameters for the microstate $\mu$. More specifically, the in-plane stress is described by the two-dimensional stress tensor $\boldsymbol{\sigma} = \tau\mathbf{I}$, where $\tau = (\sigma_{xx} + \sigma_{yy})/2$ is positive under tension and has units of force per unit length, consistent with the convention used by Bitbol et al. \cite{bitbol2012bilayer} and Durand \cite{durand2022frame} for describing elasticity in two-dimensional membranes.

We can use the above quantity to compute the macroscopic probability of a given family of microstates. Similarly to our previous work \cite{jeffries2025prediction, jeffries2026general}, we can decompose our alloy system into local chemical environments by performing atomic swaps at each lattice site $\sigma$, and average over the environments. To do this, we first decompose the total partition function of a given configuration into single-site contributions, implicitly assuming that the concentration of vacancies is sufficiently small such that the correlations between lattice sites are negligible, namely:

\begin{equation}
    Z = \prod_\sigma Z_\sigma
\end{equation}

where the local partition function enumerates over the possible microstates at site $\sigma$:

\begin{equation}
    \begin{aligned}
        Z_\sigma = e^{-\beta\left( \varepsilon_\sigma -\tau a_\sigma \right)} +\sum_\alpha e^{-\beta\left(E_\sigma^{(\alpha)} - \tau A_\sigma^{(\alpha)} - \mu_\alpha\right)}
    \end{aligned}
\end{equation}

where $\varepsilon_\sigma$ and $a_\sigma$ are respectively the energy and area of the vacant microstate, $E_\sigma^{(\alpha)}$ is the energy of the microstate where $\alpha$ occupies site $\sigma$, and $\beta = 1/k_BT$. Here, $\alpha$ denotes chalcogen types $\alpha \in \{\text{S}, \text{Se}, \text{Te}\}$. Then, the probability $\sigma$ is vacant is:

\begin{equation}
    p_\sigma = \frac{e^{-\beta\left(\varepsilon_\sigma - \tau a_\sigma\right)}}{Z_\sigma} = \frac{1}{1 + \sum_\alpha e^{\beta\mathcal{H}_\sigma^{(\alpha)}}}
\end{equation}

where the $\mathcal{H}_\sigma^{(\alpha)}$ is the enthalpic penalty of swapping an atom of type $\alpha$ with a vacancy at site $\sigma$:

\begin{equation}\label{eq:effective-formation-energy}
    \mathcal{H}_\sigma^{(\alpha)} = \varepsilon_\sigma - E_\sigma^{(\alpha)} - \tau\left(a_\sigma - A_\sigma^{(\alpha)}\right) + \mu_\alpha 
\end{equation}

Then, the global vacancy concentration is the average of $p_\sigma$ over the chalcogen sites:

\begin{equation}\label{eq:concentration}
    \begin{aligned}
        x_\text{V} &= \left\langle \frac{1}{1+\sum_\alpha e^{\beta\mathcal{H}_\sigma^{(\alpha)}}}\right\rangle
    \end{aligned}
\end{equation}

of which we can obtain an effective, temperature-dependent formation energy $E_\text{form}$ and area $A_\text{form}$:

\begin{equation}\label{eq:formation-energy}
    \begin{aligned}
        E_\text{form} &= -\left(\frac{\partial\ln x_\text{V}}{\partial\beta}\right)_{\beta\tau}\\
        &= \frac{1}{x_\text{V}}\left\langle \frac{\sum_\alpha \mathcal{H}_\sigma^{(\alpha)} e^{\beta\mathcal{H}_\sigma^{(\alpha)}}}{\left(  1 + \sum_\alpha e^{\beta\mathcal{H}_\sigma^{(\alpha)}} \right)^2}\right\rangle \\
        A_\text{form} &= \left(\frac{\partial\ln x_\text{V}}{\partial (\beta\tau)}\right)_\beta \\
        &=\frac{1}{x_\text{V}}\left\langle \frac{\sum_\alpha \left(a_\sigma - A_\sigma^{(\alpha)}\right) e^{\beta\mathcal{H}_\sigma^{(\alpha)}}}{\left(  1 + \sum_\alpha e^{\beta\mathcal{H}_\sigma^{(\alpha)}} \right)^2}\right\rangle
    \end{aligned}
\end{equation}

where we implicitly evaluate all $\mathcal{H}_\sigma^{(\alpha)}$'s along the $\tau = 0$ thermodynamic surface. Here, the formation energy and area should be interpreted as components of a macroscopic formation free energy \cite{jeffries2026general}. Namely, under our chosen ensemble, the thermodynamic potential that is minimized is:

\begin{equation}
    \Omega = U - \tau A - TS - \sum_\alpha \mu_\alpha N_\alpha
\end{equation}

where $U$ is the internal energy and $S$ is entropy. Then, the formation free energy for a vacancy is:

\begin{equation}
    \Omega^* - \Omega^\circ = E_\text{form} - \tau A_\text{form} - TS_\text{form}
\end{equation}

where $\Omega^*$ is the free energy of the subsystem of microstates with 1 vacancy and $\Omega^\circ$ is the free energy of the subsystem of pristine microstates. Here, for $\SI{0}{K}$ calculations, $S$ should be interpreted as only including configurational terms. Finite-temperature corrections, i.e. vibrational entropy, are not accounted for within this work.

\section{Methods}

Here we seek an on-lattice interatomic potential that well-describes the interaction of a vacancy and a complex chemical environment in the chalcogen layer.  To do this, we create an \textit{ab-initio} dataset containing vacancies, and build a tensor cluster expansion (TCE) \cite{jeffries2026generalized} model to the configurations in this dataset.

We begin by augmenting a previous dataset containing relaxation trajectories of 100 pristine $(\text{W},\text{Mo},\text{Ta})(\text{S},\text{Se},\text{Te})_2$ monolayers \cite{jeffries2026tensor, he-tmd-dataset}. For each pristine, non-relaxed monolayer, we create 10 defective monolayers by creating a vacancy at a randomly chosen chalcogen site using the Atomic Simulation Enviroment (ASE) \cite{hjorth2017atomic}.

We then, using \verb|tce-lib|, decorate each defective monolayer with a TCE feature vector with the same cluster basis as Ref.~\cite{jeffries2026tensor} and select a size-50 subset of the defective monolayer via greedy maximum-entropy subset selection.

Then, for each defective monolayer selected by the subset selection, we structurally relax the sample using the Vienna Ab initio Simulation Package (VASP) \cite{kresse1993ab, kresse1996efficiency, kresse1996software} with the projector-augmented-wave (PAW) \cite{kresse1999ultrasoft} method and the Perdew–Burke–Ernzerhof (PBE) exchange-correlation functional \cite{perdew1996generalized}, a plane-wave energy cutoff of $\SI{500}{eV}$, and a $3\times 3\times 1$ $\Gamma$-centered $k$-point mesh \cite{monkhorst1976special}. Structural relaxations were performed using Gaussian smearing with a $\SI{0.1}{eV}$ width. During both the relaxations, we fix the out-of-plane lattice parameter $\mathbf{c}$, while letting the in-plane lattice parameters $\mathbf{a}$ and $\mathbf{b}$ evolve freely. For relaxing the bulk chalcogen samples, we use the same VASP settings, but letting all lattice parameters evolve freely.

We then match each defective monolayer with its corresponding pristine parent, and, similarly to Musa et al. \cite{musa2025accelerating}, use $\Delta$-training to fit a broken bond TCE model to both energy and area changes $\Delta E$ and $\Delta A$, namely:

\begin{equation}\label{eq:contractions}
    \begin{aligned}
        \Delta E &= \sum_{[\ell]\in\Lambda} \varepsilon_{\alpha_1\cdots\alpha_m}^{[\ell]}\Delta N_{\alpha_1\cdots\alpha_m}^{[\ell]} \\
        \Delta A &= \sum_{[\ell]\in\Lambda} \chi_{\alpha_1\cdots\alpha_m}^{[\ell]}\Delta N_{\alpha_1\cdots\alpha_m}^{[\ell]}
    \end{aligned}
\end{equation}

where $\Lambda$ denotes the chosen set of cluster topologies, $[\ell]$ denotes the equivalence class of a cluster topology $\ell$, $\boldsymbol{\alpha} = (\alpha_1, \cdots, \alpha_m)$ denotes the $m$ chemical species within that cluster (including the vacancy as its own type), $\Delta N_{\alpha_1\cdots\alpha_m}^{[\ell]}$ denotes the number of $([\ell], \boldsymbol{\alpha})$ clusters broken/created when playing the vacancy in the pristine configuration, and $\varepsilon_{\alpha_1\cdots\alpha_m}^{[\ell]}$ and $\chi_{\alpha_1\cdots\alpha_m}^{[\ell]}$ are learnable coefficients. In this framework, the empty topology $\varnothing$ is implicitly included within the cluster topologies $\Lambda$, corresponding to point clusters.

Using \verb|tce-lib| to construct the cluster-based feature vectors and \verb|scikit-learn| for regression \cite{scikit-learn}, we fit the interaction coefficients by minimizing the following $L^1$-regularized loss functions, promoting sparsity in the resulting models \cite{tibshirani1996regression}:

\begin{equation}\label{eq:fitted}
    \begin{aligned}
        L_1 &= \frac{1}{2N}\sum_{s=1}^N \left ( \Delta E_s - \tilde{\boldsymbol{\varepsilon}}:\Delta\tilde{\mathbf{N}}_s \right)^2 + \lambda_1 \left\|\tilde{\boldsymbol{\varepsilon}}\right\|_{\mathbf{1}} \\
        L_2 &= \frac{1}{2N}\sum_{s=1}^N \left ( \Delta A_s - \tilde{\boldsymbol{\chi}}:\Delta\tilde{\mathbf{N}}_s \right)^2 + \lambda_2 \left\|\tilde{\boldsymbol{\chi}}\right\|_{\mathbf{1}}
    \end{aligned}
\end{equation}

where $\Delta E_s$ and $\Delta A_s$ are respectively the changes in relaxed energy and area in sample $s$ from DFT, $\Delta\tilde{\mathbf{N}}_s$ is the change in cluster counts (both between the vacant and pristine sample $s$, normalized to have $0$ mean and unit standard deviation in the training set), $:$ denotes the tensor dot product, $\lambda_{1/2}$ are regularization parameters (which we choose via leave-one-out cross-validation), and $\left\|\cdot\right\|_{\mathbf{1}}$ denotes the $L^1$ tensor norm:

\begin{equation}
    \begin{aligned}
        \left\|\tilde{\boldsymbol{\varepsilon}}\right\|_{\mathbf{1}} &= \sum_{[\ell]\in\Lambda} \sum_{\alpha_1\cdots\alpha_m}\left|\tilde{\varepsilon}_{\alpha_1\cdots\alpha_m}^{[\ell]}\right| \\
        \left\|\tilde{\boldsymbol{\chi}}\right\|_{\mathbf{1}} &= \sum_{[\ell]\in\Lambda} \sum_{\alpha_1\cdots\alpha_m}\left|\tilde{\chi}_{\alpha_1\cdots\alpha_m}^{[\ell]}\right|
    \end{aligned}
\end{equation}

Here, $\tilde{\boldsymbol{\varepsilon}}$ and $\tilde{\boldsymbol{\chi}}$ differ from $\boldsymbol{\varepsilon}$ and $\boldsymbol{\chi}$ via the inverse of the standard-scaler transformation performed on the features, i.e. $\Delta\tilde{N}_{\boldsymbol{\alpha}}^{[\ell]} = \Delta N_{\boldsymbol{\alpha}}^{[\ell]} / \sigma_{\boldsymbol{\alpha}}^{[\ell]}$ is rescaled by the standard deviation, yielding $\tilde{\varepsilon}_{\boldsymbol{\alpha}}^{[\ell]} = \sigma_{\boldsymbol{\alpha}}^{[\ell]}\varepsilon_{\boldsymbol{\alpha}}^{[\ell]}$.

We note again that the empty topology, $\varnothing\in\Lambda$, corresponding to point clusters, is implicitly part of the complete cluster basis as a result of the recentering, i.e. $\Delta{N}_{\boldsymbol{\alpha}}^{[\ell]}$ has a non-zero mean throughout the dataset, so that the transformation $\Delta \mathbf{N}\to\Delta\Tilde{\mathbf{N}}$ introduces an intercept. Because the removed atom may have different chemical species across samples, these point-cluster contributions are generally sample-dependent and therefore cannot be represented exactly by a single intercept. In the present implementation, \verb|tce-lib| constructs the non-point-cluster basis $\Lambda\setminus\{\varnothing\}$, while the regression includes an intercept. This intercept absorbs the mean point-cluster contribution, whereas any species-dependent variation must be captured either by explicitly including the point-cluster differences as features or by introducing species-dependent offsets. Namely, for a sample $s$, in which a chalcogen of species $\alpha_s$ is replaced by a vacancy (of type $\text{X}$), the change in point cluster counts is:

\begin{equation}
    \Delta N_{\alpha, s}^{\varnothing} = \delta_{\alpha \text{X}} - \delta_{\alpha\alpha_s}
\end{equation}

The corresponding mean point-cluster contribution, which approximately determines the fitted intercept, is therefore:

\begin{equation}
    \Delta E^{\varnothing} \approx \varepsilon_\text{X}^{\varnothing} - \frac{1}{N}\sum_{s=1}^N \delta_{\alpha\alpha_s} \varepsilon_{\alpha_s}^{\varnothing}
\end{equation}

i.e. the inclusion of the intercept approximates energy differences arising from point cluster differences in the chalcogen transmutations, and similarly for the area contribution with the tensor $\chi_\alpha^{(\varnothing)}$. This separation is analogous to expressing alloy energies as mixing energies relative to composition-weighted end-member reference energies \cite{chang2019clease, aangqvist2019icet, rigamonti2024cell}, with an analogous construction for the area, i.e. the point-cluster terms provide a composition-dependent baseline, while the remaining cluster terms describe deviations from that baseline.

\begin{figure}[H]
    \centering
    \includegraphics[width=\linewidth]{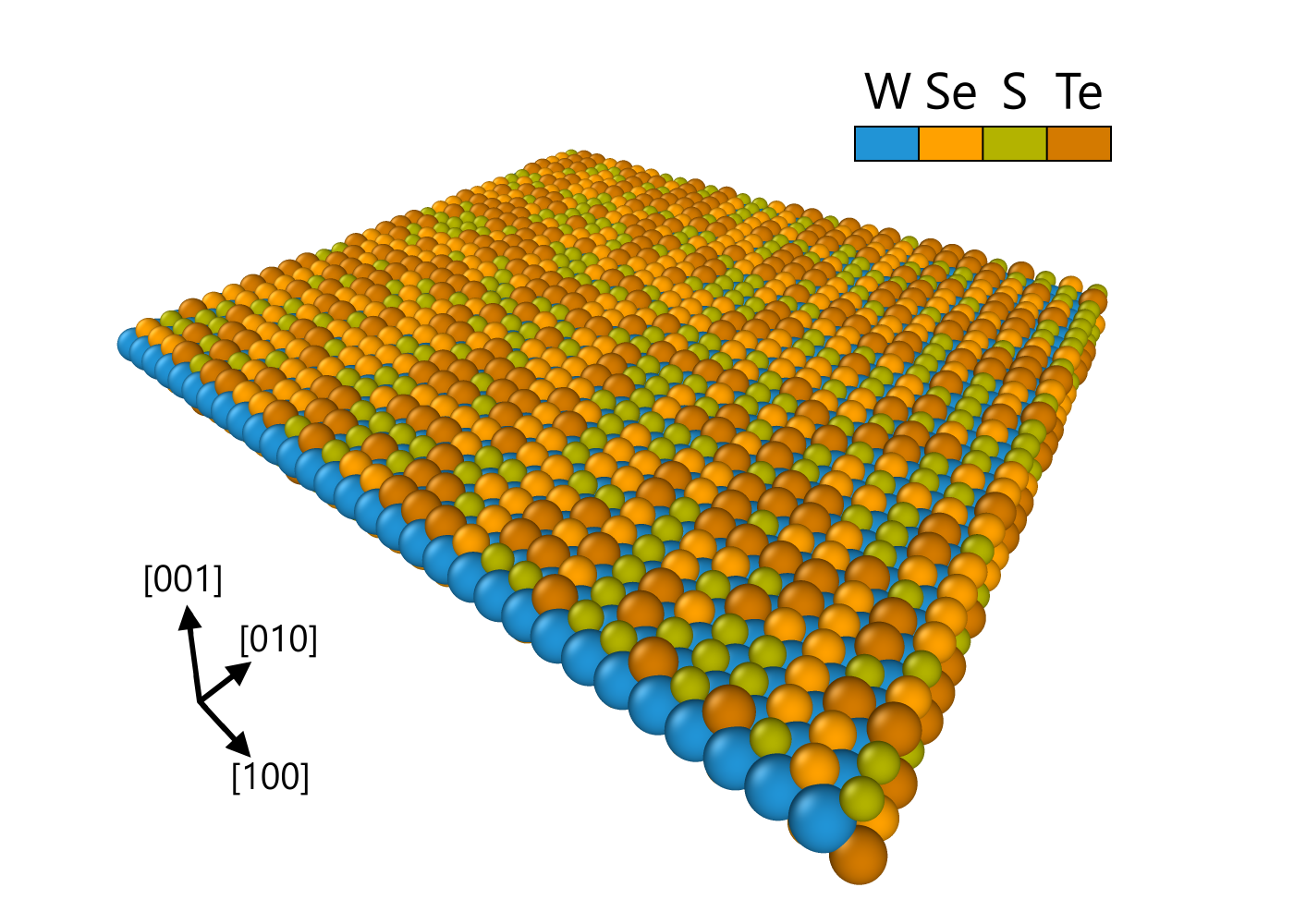}
    \caption{Example alloyed monolayer with composition $\text{W}(\text{S}\text{Se}\text{Te})_2$ rendered with the Open Visualization Tool (OVITO) \cite{stukowski2010visualization}.}
    \label{fig:alloy-vis}
\end{figure}

We then, using ASE, create $30\times 30$ monolayers with composition $M(\text{S}_{1-x-y}\text{Se}_x\text{Te}_y)_2$, where $M\in\{\text{W}, \text{Mo}, \text{Ta}\}$, with a vacuum of $\SI{20}{\AA}$. In Figure~\ref{fig:alloy-vis}, we show an example of one of these monolayers.

We then compute the effective vacancy formation energy and area from the trained TCE model by:

\begin{itemize}
    \item Choosing a random chalcogen site $\sigma$
    \item Place a vacancy at $\sigma$
    \item Place each different chalcogen type $\alpha$ at site $\sigma$
    \item Compute the broken-bond tensor $\Delta N_{\alpha_1\cdots\alpha_m}^{[\ell]}$ for each $\alpha$-vacancy pair using \verb|tce-lib|
    \item Predict the relaxed energy $\Delta E$ and area differences $\Delta A$ for all chalcogen types from Eq.~\eqref{eq:contractions} with interaction coefficients fitted from Eq.~\eqref{eq:fitted}
\end{itemize}

and repeating for 100 chalcogen sites, using the resulting distribution of energy differences in Eq.~\eqref{eq:formation-energy} along the $\tau = 0$ thermodynamic hypersurface. We then compute the chemical potentials in the chalcogen-rich limit:

\begin{equation}
    \mu_\alpha = \frac{E_\alpha}{N}
\end{equation}

i.e. as the total energy per atom of the most stable allotropes for each bulk chalcogen according to the Materials Project (MP) database \cite{jain2013commentary, ong2013python}, using the same VASP settings as above, where $E_\alpha$ is the (recomputed) energy of the pure $\alpha$ solid and $N$ is the number of atoms within that structure. The computed chemical potentials are reported in Tab.~\ref{tab:chalcogen-allotropes}. In this limit, $\mu_\alpha$ is minimized with respect to possible chalcogen reservoir choices, so that the local formation enthalpy in Eq.~\eqref{eq:effective-formation-energy} is minimized with respect to reservoir choice.

\begin{table}[H]
    \centering
    \begin{tabular}{|c|c|c|c|}
    \hline
    $\alpha$ & MP-ID & Space group & $\mu_\alpha$ (eV) \\
    \hline
    $\text{S}$ & 77 & $Fddd$ & $-4.14$ \\
    \hline
    $\text{Se}$ & 570481 & $P2_1/c$ & $-3.51$ \\
    \hline
    $\text{Te}$ & 19 & $P3_1 21$ & $-3.14$ \\
    \hline
    \end{tabular}
    \caption{Chemical potentials of the chalcogen types computed using VASP, labeled by the Material ID within the MP database (MP-ID).}
    \label{tab:chalcogen-allotropes}
\end{table}

We note that each energy evaluation above, not including the chemical potentials, is evaluated from an energy difference, rather than an absolute energy. This is specifically advantageous to the TCE method, in which we can use interaction coefficients fitted from cluster count $\Delta$'s to compute energy differences in a broken-bond-like fashion with system-size-independent efficiency. I.e., rather than learning the entire potential energy surface from individual configurations, we learn potential energy differences from pairs of configurations.

%% file: sections/results.tex
\section{Results}

\begin{figure}[H]
    \centering
    \includegraphics[width=\linewidth]{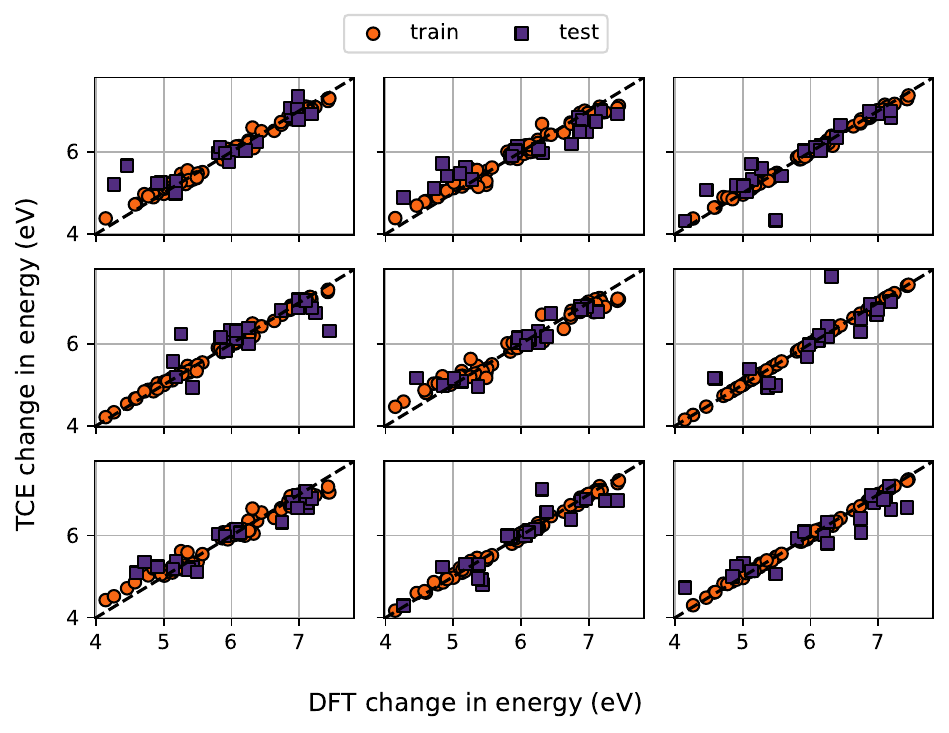}
    \includegraphics[width=\linewidth]{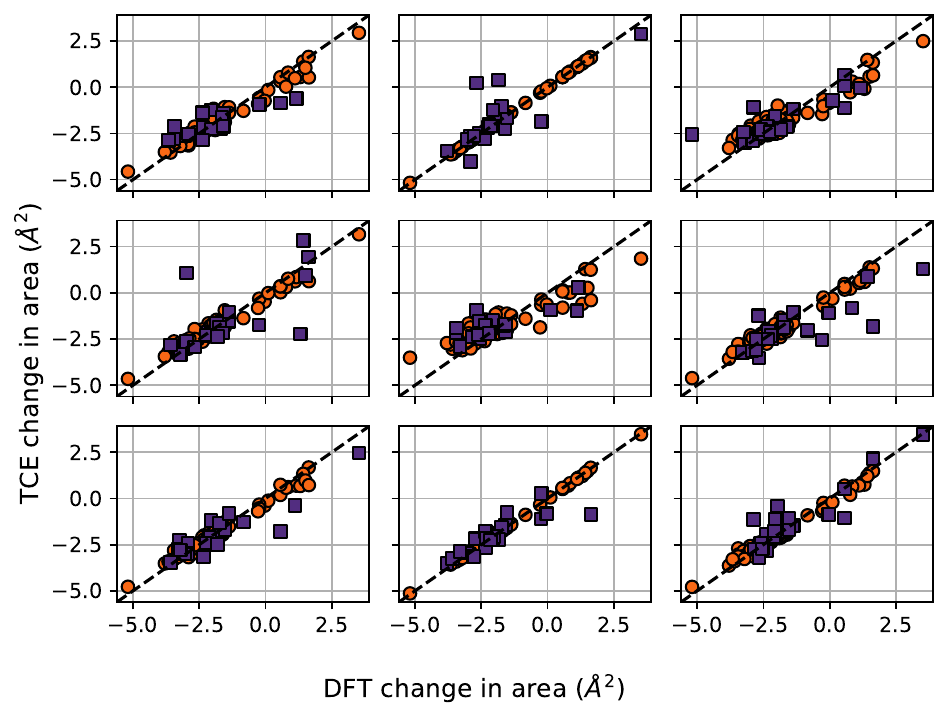}
    \caption{Parity plots of $\Delta E$ (top) and $\Delta A$ (bottom) for the fitted TCE model for nine different test-train splits \cite{matplotlib}.}
    \label{fig:parity}
\end{figure}

We find that the TCE model well-fits both the $\Delta E$ and $\Delta A$ targets from Eq.~\eqref{eq:fitted}. Each train-test split fits both targets with similar error in the training and test sets (Fig.~\ref{fig:parity}).

Both models fit the target data reasonably well, with better fits obtained for energy differences than for area differences, with respective $r^2$ values of $0.98$ vs. $0.88$ when fitting on the whole dataset. We hypothesize that this difference is due to anisotropic changes in geometry upon the relaxation of the vacant state, of which are likely to include non-negligible equivariant physics. This may pose a challenge when fitting to an area target, since the TCE Hamiltonian is constructed from invariant features $N_{\alpha_1\cdots\alpha_m}^{[\ell]}$. For our dataset, it seems that this issue is minimal, but an exploration of constructing invariant features and predicting tensorial relaxation tensors rather than scalar relaxation areas, is of future interest.

\begin{figure*}[t]
    \centering
    \includegraphics[width=\linewidth]{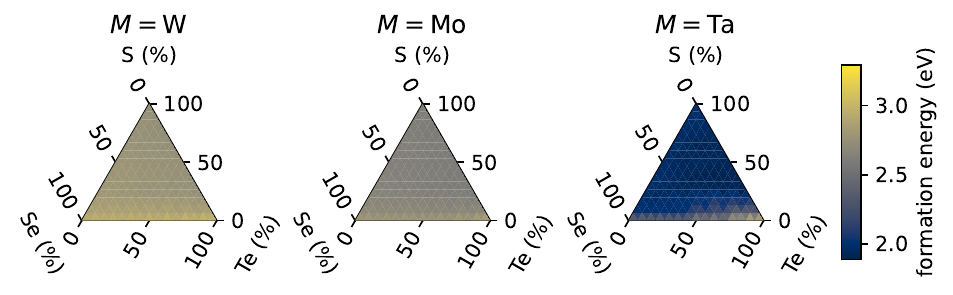}
    \includegraphics[width=\linewidth]{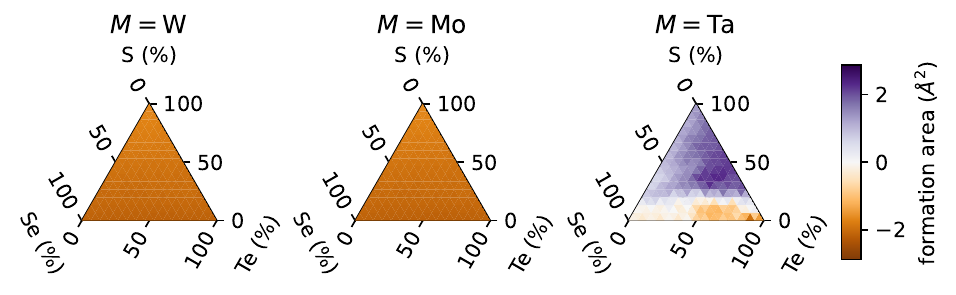}
    \caption{Formation energy $E_\text{form}$ (top) and area $A_\text{form}$ (bottom) for the vacancy in the $M(\text{S}_{1-x-y}\text{Se}_x\text{Te}_y)_2$ monolayer systems at $\SI{300}{K}$, where $M\in\{\text{W},\text{Mo},\text{Ta}\}$ rendered with matplotlib \cite{matplotlib} and mpltern \cite{mpltern}.}
    \label{fig:form}
\end{figure*}

When deploying the model and computing the thermodynamic formation energies and areas from Eq.\eqref{eq:formation-energy}, we find that, at zero stress, the stability of the vacancy varies significantly more with respect to the metal $M$ than the composition of the chalcogen layers, with significant variations in $E_\text{form}$ only occurring within the very dilute $\text{S}$-regime (Fig.~\ref{fig:form}). We additionally find that the formation area $A_\text{form}$ is largely a constant for $M = \text{W}$ or $M = \text{Mo}$, regardless of the chalcogen composition. Here, for these systems, $A_\text{form} < 0$, meaning that the formation of a vacancy contracts the monolayer. This is consistent with an experimental study by Albaridy et al. in $\text{Mo}\text{S}_2$ where they found that compressive biaxial strain stabilizes $\text{S}$ vacancies \cite{albaridy2023strain}.

However, we find that the $\text{Ta}$-based monolayers have a significantly different trend. Namely that, the vacancy formation area varies significantly over the composition range, with a sign change around the $\text{S} = 20\%$ contour. This prediction means physically, that, in the dilute-$\text{S}$ regime, the formation of a vacancy contracts the monolayer, while in the rich-$\text{S}$ regime, the same formation expands the monolayer.

\begin{figure}[H]
    \centering
    \includegraphics[width=\columnwidth]{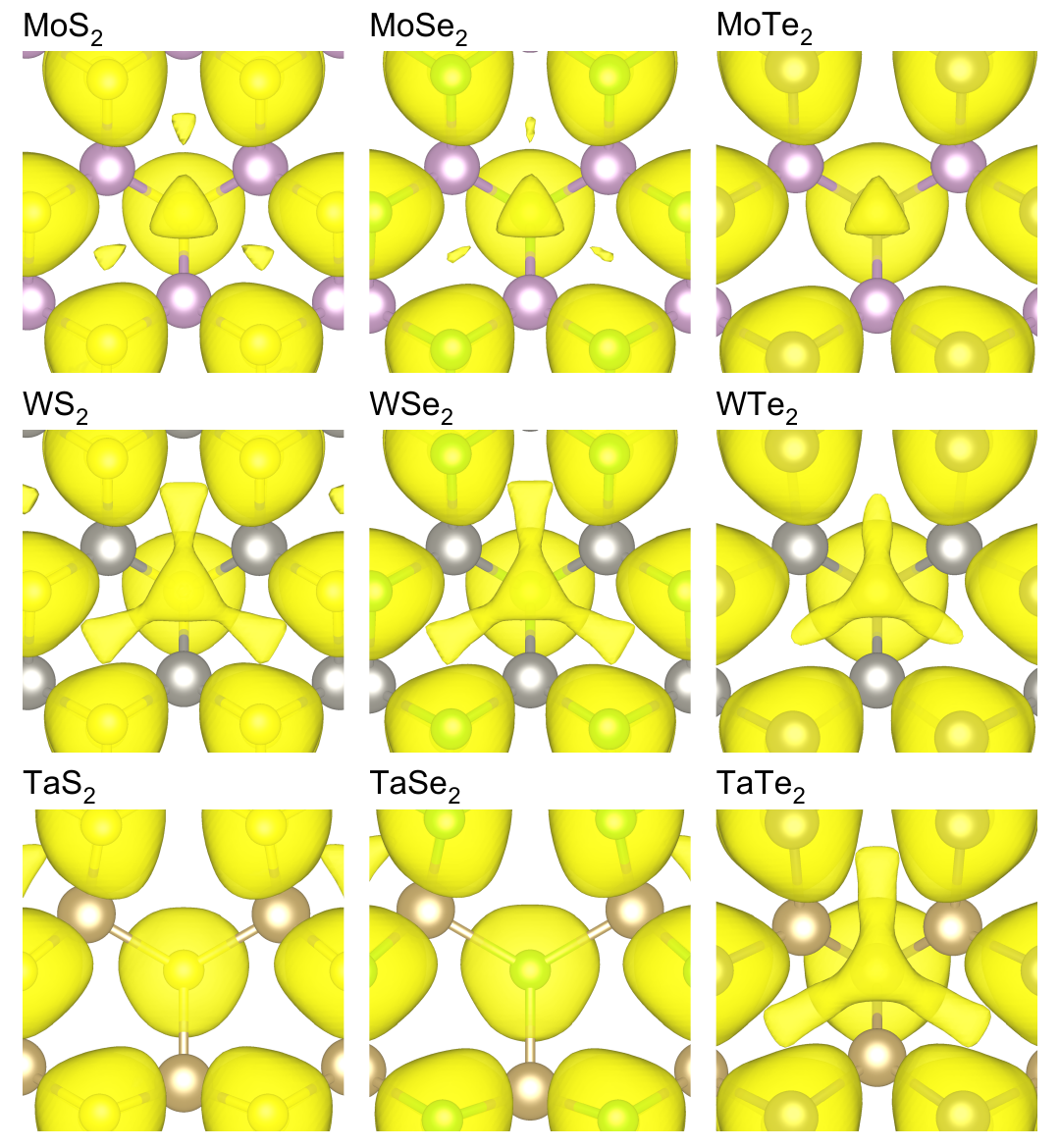}
    \caption{ELF around chalcogen vacancies in the pure $MX_2$ monolayers. Yellow isosurfaces are plotted at an ELF value of $0.5$, rendered with Visualization for Electronic and STructural Analysis (VESTA) \cite{momma2011vesta}.}
    \label{fig:ELFs}
\end{figure}

This structural response is consistent with the electron localization within vacancies in the pure systems. For $M = \mathrm{W}$ or $M = \mathrm{Mo}$, our electron localization function (ELF) \cite{silvi1994classification} calculations reveal pronounced electron localization at the chalcogen vacancy, within the region bounded by the three neighboring metal atoms (Fig.~\ref{fig:ELFs}). This agrees with the vacancy-induced electride character previously reported for these systems~\cite{sun2024tunableelectrides}. In our calculations, this localization accompanies contraction around the vacancy. $\text{Ta}\text{S}_2$ and $\text{Ta}\text{Se}_2$ instead exhibit weak localization and an expanded local geometry, whereas $\text{Ta}\text{Te}_2$ displays both localization and contraction.

The distinct response of $\text{Ta}\text{Te}_2$ is consistent with the bonding behavior reported for $T$-$\text{Ta}\text{Te}_2$, where the overlap of Te and Ta bands allows structural changes to redistribute electrons into Ta--Ta bonding states. In that system, stronger Ta--Ta bonding can
stabilize a reconstruction despite the energetic cost of deforming the surrounding Ta--Te network~\cite{silvaguillen2025tate2}. The contraction observed around the vacancy in $H$-$\text{Ta}\text{Te}_2$ is accompanied by stronger Ta--Ta interactions, consistent with a balance between metal bonding and deformation of the surrounding chalcogen framework.

In the case where the electron density within the vacancy is substantial, we find that the formation area of the vacancy from DFT is negative, i.e. the chalcogen atoms neighboring the vacancy directly interact with the electron density within the vacancy. In the absence of that electron density, the chalcogen atoms neighboring the vacancy move away from the vacancy upon relaxation, expanding the monolayer.

%% file: sections/discussion.tex
\section{Discussion}

The correlation between vacancy relaxation and electron localization (Fig.~\ref{fig:ELFs}) suggests that alloying could tune the electronic character of vacancy sites, not just their number. These differences could affect catalysis. Sun et al.\ showed that chalcogen vacancies enhance electride character in Mo- and W-based TMDs, creating localized anionic electrons at the surface. They also found weaker interstitial localization in V- and Nb-based TMDs~\cite{sun2024tunableelectrides}. Adding or removing electrons strongly changed hydrogen adsorption free energies at Mo- and W-based vacancies but had little effect at the non-electride sulfur vacancy in V- and $\mathrm{NbS}_2$~\cite{sun2024tunableelectrides}.

If these trends extend to mixed-metal TMDs, vacancies surrounded mainly by Mo or W could show stronger electride character than those in V-rich environments or Ta-rich sulfide and selenide environments. Local differences could then produce sites with distinct adsorption energies and responses to charge transfer, without requiring separate phases. Mo- and W-rich sites may be more active for reactions that benefit from vacancy-localized electrons, while weakly localizing sites contribute less through this mechanism.

The contrast between $\mathrm{TaTe}_2$ and $\mathrm{TaS}_2$ or $\mathrm{TaSe}_2$ shows that the chalcogen species also matters. Electron redistribution into Ta--Ta bonding states, as discussed for $T$-$\mathrm{TaTe}_2$, provides a possible explanation for its different structural response~\cite{silvaguillen2025tate2}. Combining metal and chalcogen alloying could therefore tune catalytic sites within one monolayer to optimize for suitable adsorption and charge transfer in a given reaction.

\begin{figure}[H]
    \centering
    \includegraphics[width=\linewidth]{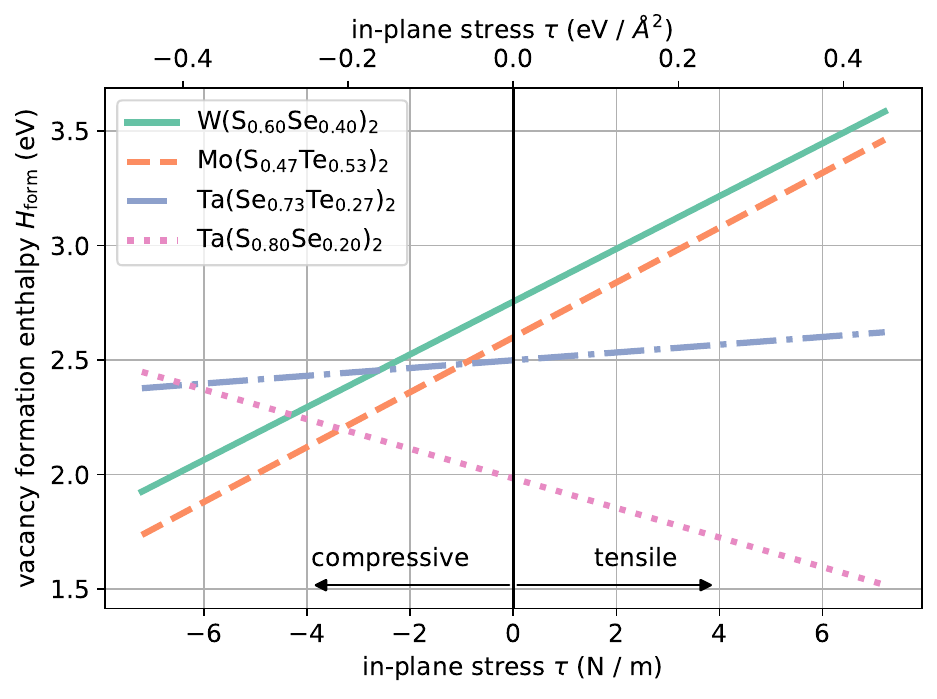}
    \includegraphics[width=\linewidth]{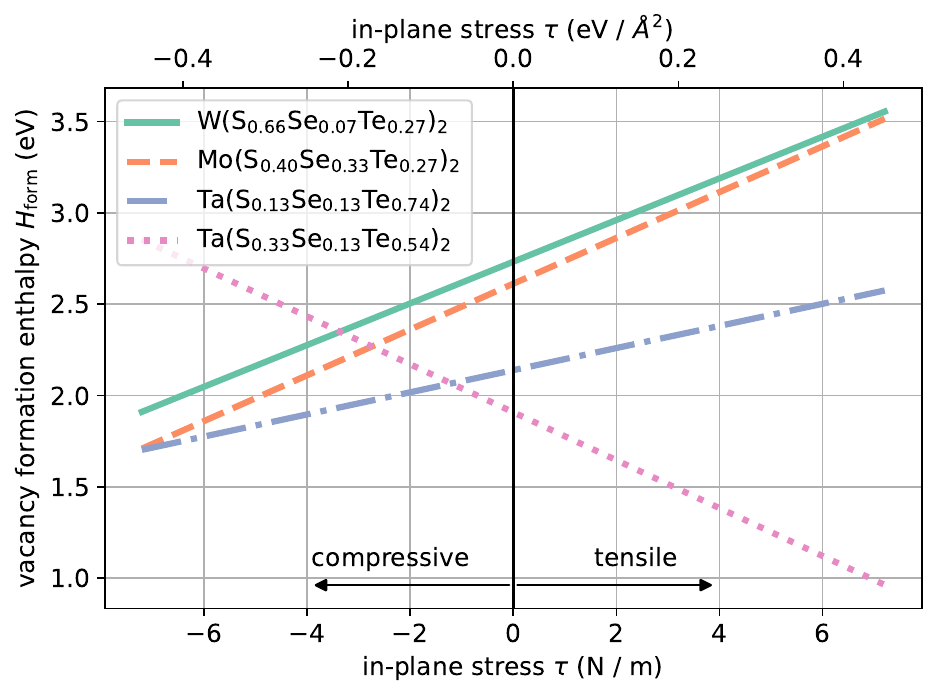}
    \caption{Formation enthalpy from Eq.~\eqref{eq:expand} in some arbitrary binary (top) and ternary (bottom) compositions at $\SI{300}{K}$, neglecting the quadratic stress dependence in the $\mathcal{O}(\tau^2)$ terms.}
    \label{fig:stress-dep}
\end{figure}

The results presented in this work are computed along the zero-stress contour $\tau = 0$. However, under a non-zero stress $\tau$, the quantity driving the stability of the vacancy is the formation enthalpy $H_\text{form}$:

\begin{equation}\label{eq:expand}
    H_\text{form} = E_\text{form} - \tau A_\text{form} + \mathcal{O}(\tau^2)
\end{equation}

rather than just solely the formation energy $E_\text{form}$. Our results presented therefore provide a natural route for high throughput-prediction of vacancy stability under small finite stress, and therefore of functionalization of concentrated TMDs in a strain engineering context. For example, our results predict that, for the $\text{W}$- and $\text{Mo}$-based TMDs, the formation area of a vacancy is negative, meaning that compression (i.e. $\tau < 0$) stabilizes vacancies, which is consistent with experimental literature on $\text{Mo}\text{S}_2$ \cite{albaridy2023strain}. However, this is in contrast to the $\text{Ta}$-based systems, in which the established framework predicts that the strain response changes sharply with composition, with vacancies becoming stabilized by compressive stress in $\text{Te}$-rich compositions and destabilized by compressive stress in $\text{Te}$-poor compositions. For example, for $\text{W}(\text{S}_{0.66}\text{Se}_{0.07}\text{Te}_{0.27})_2$,  $\text{Mo}(\text{S}_{0.40}\text{Se}_{0.13}\text{Te}_{0.27})_2$, and $\text{Ta}(\text{S}_{0.13}\text{Se}_{0.13}\text{Te}_{0.74})_2$, we find that the formation enthalpy increases by roughly $\SI{0.75}{eV}$-$\SI{1.0}{eV}$ upon a tensile stress of $\SI{6}{N/m}$. In contrast, the formation enthalpy decreases by about $\SI{2.0}{eV}$ in $\text{Ta}(\text{S}_{0.33}\text{S}_{0.13}\text{Te}_{0.54})_2$ under the same tensile stress (Fig.~\ref{fig:stress-dep}). Here, the decrease is the same for the corresponding compressive stress (i.e. the curve is symmetric about $\tau = 0$), but this is because of the neglection of the quadratic terms in Eq.~\eqref{eq:expand}, and may not hold for sufficiently high stresses.

More broadly, this result suggests that alloying can significantly change the response of the stability of the vacancy upon mechanical loading, i.e. $A_\text{form}$, without substantially changing the stability at zero stress, i.e. $E_\text{form}$, without performing additional atomistic calculations at finite stresses. For example, in Figure~\ref{fig:stress-dep}, we predict that stresses of the order of $\SI{5}{N/m}$ largely do not affect the stability of the vacancy in $H$-$\text{Ta}(\text{Se}_{0.73}\text{Te}_{0.27})_2$. Such a result is of potential interest to the strain engineering community. E.g., in Figure~\ref{fig:form}, we find distinct compositional regimes in which the vacancy is destabilized or stabilized by compressive stress, with a size-able $A_\text{form} \approx 0$ band. For example, at a composition and temperature in which $A_\text{form} \neq 0$, stress can measurably change the number of available vacancies, which is potentially useful for maximizing catalytic activity under strain, similar to experiments on strain-dependent catalytic activity in $\text{Mo}\text{S}_2$ by Li et al. \cite{li2016activating}. Conversely, at a composition in which $A_\text{form}\approx 0$, the population of vacancies is largely insensitive to mechanical load. This is potentially useful in applications where tightly controlling the vacancy density is of interest. For example, Gao et al. found that, in $\text{Mo}\text{S}_2$, vacancy enrichment was associated with a negative threshold-voltage drift approaching $\SI{6}{V}$, with further evolution into nanopores promoting additional transistor degregation \cite{gao2023deciphering}. Furthermore, various device fabrication methods might introduce unintended residual strain. For example, Michail et al. found residual strain patterns in both $\text{Mo}\text{S}_2$ and $\text{W}\text{Se}_2$ transistor structures, without any external mechanical load, attributed to transfer and subsequent fabrication steps \cite{michail2024biaxial}. Therefore,  it is potentially of interest to fabricate a device in which the vacancy concentration is independent of such fabrication steps. Conversely, in applications where vacancies are deliberately introduced for defect engineering or functionalization, controlling their concentration is equally important. Reducing the sensitivity of vacancy formation to residual strain could therefore enable more reproducible defect concentrations and greater control over the resulting material properties. However, we also expect that the quadratic term in Eq.~\eqref{eq:expand} is not necessarily negligible. Since, the formation area depends analytically on $\tau$ (Eq.~\eqref{eq:formation-energy}),  the $\mathcal{O}(\tau^2)$ terms can be computed to arbitrary accuracy, while still only depending on the $\tau = 0$ statistics.

%% file: sections/limitations.tex

We note that, in this work, we neglect the effects of vibrational entropy on the stability of the vacancies. At low temperature and stress, this effect should largely be negligible. For example, Akkoush et al. found that the predicted temperature at which monovacancies become more stable than adatoms strongly depends on the inclusion of vibrational contributions in a subset of our $MX_2$ systems \cite{akkoush2024hybrid}. Similarly, our results apply in the chalcogen-rich limit, which is a commonly used reference condition in literature \cite{komsa2015native, noh2014stability, gao2025point}. Notably, Holtzman et al. showed that a full thermodynamic treatment of the chemical potentials can strongly affect the prediction of the thermodynamics of the vacancies in $\text{W}\text{Se}_2$ and $\text{Mo}\text{Se}_2$ \cite{holtzman2024equilibrium}. This effect is potentially even more complex in the solid solutions presented in this study, and an exploration of this effect is similarly of interest.

We note that the results presented in this study apply to the $H$ phase of the studied TMDs. This phase restriction may affect interpretation for compositions where competing phases are close in energy, as in $\text{Mo}\text{Te}_2$, or where the $T$ phase is favored; such phase competition has been reported in Ta-containing TMDs \cite{duerloo2014structural, kim2024phase}. However, experimental literature suggests that the $H$ phases are experimentally viable in a large subset of these systems. For example, Fraser et al. found that using $\text{Mo}$ as a seed layer promotes the growth of $\text{Mo}\text{Te}_2$ under CVD growth \cite{fraser2020selective}, Dombrowski et al. found that $H$-$\text{Ta}\text{S}_2$ can be grown on $\text{Au}(111)$ surfaces by evaporating $\text{Ta}$ in a $\text{H}_2\text{S}$ background \cite{dombrowski2023phase}, Nakata et al. found that $\text{Ta}\text{Se}_2$ can be selectively fabricated with either a $H$ or $T$ crystal structure on graphene \cite{nakata2018selective}, Ando et al. found that $\text{W}\text{Te}_2$ can be selectively fabricated with either a $H$ or $T'$ crystal structure (also on graphene) \cite{ando2024selective}, and Di Bernardo et al. found that molecular beam epitaxy promotes a $H$ phase coexisting with a $T$ phase in $\text{Ta}\text{Te}_2$ \cite{di2023metastable}. Our results, therefore, should be interpreted as the prediction of vacancy properties within stable or metastable $H$ basins, depending on composition. Future work incorporating the $T$ phases into the TCE model is therefore of interest. 

Lastly, the TCE model fitted in this work is strictly built upon rotationally invariant features $N_{\alpha_1\cdots\alpha_m}^{[\ell]}$. This may present a limitation in cases where the properties of the vacancy depend strongly upon equivariant physics, e.g. spin-orbit coupling in vacancy-induced in-gap states in $\text{Mo}\text{S}_2$ \cite{aliyar2024symmetry}. Such an expressivity issue would be trivial to spot while training the model, i.e. an insufficiently expressive model would not well-fit to the data, so we expect that such effects are minimal within this study. However, a future research direction is the inclusion of rotationally equivariant features, e.g. using atomic cluster expansion potentials \cite{drautz2019atomic, batatia2022mace}.

%% file: sections/conclusions.tex
\section{Conclusions}

In this work, we use a statistical framework to compute chalcogen vacancy thermodynamics in $H$-$M(\text{S}, \text{Se},\text{Te})_2$ monolayers, where $M = \text{W}$, $\text{Mo}$, or $\text{Ta}$, using a DFT-fitted TCE model as a driver for energetics, over the full chalcogen composition range. We find that the vacancy formation area strongly depends on chalcogen composition in the $\text{Ta}$-based monolayer, in contrast to the $\text{W}$- and $\text{Mo}$-based monolayers, which is consistent with the electronic structure of the vacancy in the pure $MX_2$ systems, where $X = \text{S}$, $\text{Se}$, or $\text{Te}$.

Namely, we predict that, for the $\text{Ta}$-based monolayers, the vacancy formation area is positive under $\text{Te}$-poor conditions, i.e. the monolayer's in-plane lattice parameters expand upon the introduction of a vacancy. Conversely, under $\text{Te}$-rich conditions, we predict that the monolayer contracts when introducing a vacancy. This is in contrast with the $\text{W}$- and $\text{Mo}$-based monolayers, in which the vacancy formation area is predicted to always be negative, regardless of chalcogen composition. 

This formulation bridges the gap between the physical rigor of DFT calculations and the large design space of concentrated TMD monolayers, and our results showcase an interplay between response of strain on vacancy stability and the electronic structure of said vacancies.

%% file: sections/data_availability.tex
\section{Data Availability}

The data in this study will be made available upon reasonable request.

%% file: sections/acknowledgements.tex
\section{Acknowledgments}

J. Jeffries, E. Martinez, and E. Zarkadoula acknowledge support by the U.S. Department of Energy, Office of Science, Office of Workforce Development for Teachers and Scientists, Office of Science Graduate Student Research (SCGSR) program. The SCGSR program is administered by the Oak Ridge Institute for Science and Education (ORISE) for the DOE. ORISE is managed by ORAU under contract number DESC0014664. All opinions expressed in this paper are the author’s and do not necessarily reflect the policies and views of DOE, ORAU, or ORISE.

J. Jeffries and E. Martinez acknowledge support from the U.S. Department of Energy, Office of Basic Energy Sciences, Materials Science and Engineering Division under Award No. DE-SC0022980.

E. Zarkadoula and S.~Ellis were supported by the Center for Nanophase Materials Sciences, (CNMS), which is a US Department of Energy, Office of Science User Facility at Oak Ridge National Laboratory.

A.~Ellis and S.~Ellis acknowledge support through appointments to the Education Collaboration at ORNL (ECO) and Research Student Internships (RSI) programs at Oak Ridge National Laboratory, sponsored by the U.S. Department of Energy and administered by the Oak Ridge Institute for Science and Education (ORISE). A. Ellis also acknowledges support from the Laboratory Directed Research and Development (LDRD) Program at Oak Ridge National Laboratory through the Non-Equilibrium and Emergent Transients in Advanced and Soft Materials (NEAT) initiative. This research used resources of the National Energy Research Scientific Computing Center (NERSC), a U.S. Department of Energy Office of Science User Facility, under award BES-ERCAP0035988.

Additionally, this material is based on work supported by the National Science Foundation under Grant Nos. MRI\# 2024205, MRI\# 1725573, and CRI\# 2010270 for allotment of compute time on the Clemson University Palmetto Cluster.

%% file: sections/disclaimer.tex
\section{Disclaimer}

Any opinions, findings, and conclusions or recommendations expressed in this material are those of the author(s) and do not necessarily reflect the views of the National Science Foundation.